\documentclass{article}

\usepackage{pdflscape}
\usepackage{graphicx} 
\usepackage{url}
\usepackage{amsmath}
\usepackage{xcolor}
\usepackage{soul}
\graphicspath{ {figures/}}
\usepackage{setspace}
\usepackage[a4paper, total={6in, 8in}]{geometry}
\usepackage[export]{adjustbox}
\usepackage{subcaption}
\DeclareCaptionFormat{custom}
{%
    \textbf{#1#2}\textit{\small #3}
}
\title{Electron Density as an Inductive Bias for Molecular Representation Learning}

\author{
    Ellis Baker, Shriya Peruri, Timothy Somerset,\\
    Hilbert Yuen In Lam, Josef Hanke, Sebastian Pujalte Ojeda,\\
    Michaela Brezinova, Shengyu Zhang, Michele Vendruscolo\\[1em]
    Centre for Misfolding Diseases,\\
    Yusuf Hamied Department of Chemistry,\\
    University of Cambridge\\
}

\date{\today}

\begin{document}

\maketitle

\begin{abstract}
The choice of molecular representation introduces an inductive bias that can influence the ability of machine learning methods to predict molecular properties. Since the ground-state electron density is determined by the nuclei for a given electronic state, its explicit representation does not in principle provide additional information. However, representing this information in terms of the electron density may facilitate learning, particularly in the low-data regimes characteristic of drug discovery. Here we introduce ANNEE (Autoencoding Neural Network for Embedding Electron density), a Vision Transformer trained jointly to reconstruct electron densities calculated by density functional theory and to predict molecular properties from the resulting embeddings. These embeddings exhibit approximate rotational invariance and enable accurate prediction of quantum mechanical properties. Despite being trained exclusively on QM9 molecules, ANNEE transfers to a substantially larger and more diverse chemical space, predicting aqueous solubility on AqSolDB with a mean absolute error of 0.99, outperforming Morgan fingerprints (1.33) and approaching Uni-Mol2 (0.88). To remove the cost of electronic structure calculations at inference, we introduce GRANNEE (Graph-ANNEE), a graph neural network distilled to reproduce ANNEE embeddings directly from molecular graphs. Although distillation improves the prediction of selected quantum mechanical properties from molecular graphs, the resulting embeddings do not yet offer a systematic advantage over Morgan fingerprints or conventional graph representations in the prediction of ADMET properties. Our results indicate that electron density can provide a useful inductive bias for the prediction of quantum mechanical properties, and motivate further investigations into its use for the prediction of molecular properties relevant to drug discovery.
\end{abstract}
\section{Introduction}
The development of new therapeutics is a lengthy and costly process~\cite{singh_drug_2023}. A major contribution to this cost arises from the high attrition rate of drug candidates during clinical development~\cite{dowden_trends_2019}. Computational drug discovery has emerged as a method for rapidly screening libraries to narrow down the search space of potential candidates. There are estimated to be on the order of $10^{60}$ ``drug-like'' molecules with a molecular mass of 500~Da~\cite{restrepo_chemical_2022}. Despite this vast size, at the time of writing there are fewer than 5,000 approved small-molecule drugs~\cite{drugbank_statistics}. These estimates illustrate the extent to which chemical space remains unexplored. There is therefore a need to develop more accurate methods for the \textit{in silico} screening process.

Small molecules are of particular interest for the treatment of neurological disorders, for which the ability to cross the blood–brain barrier is often an important consideration~\cite{wu_bloodbrain_2023}. To screen libraries of small-molecule drugs computationally, it is important to identify molecular representations that facilitate the learning of the properties of interest. Recent advances in machine learning have enabled the development of molecular representations in which the information provided as input is encoded in a latent space.

This can be achieved via supervised learning, where one extracts an intermediate representation from a property prediction pipeline. Models like MiniMol pre-train a graph network to predict readily available molecular properties, then fine-tune the network to predict absorption, distribution, metabolism, excretion and toxicity (ADMET) properties like solubility and bioavailability for small molecules, which are crucial for success in clinical trials~\cite{klaser_minimol_2024}.

Self-supervised learning has also been extensively used in the small-molecule field. A Simplified Molecular Input Line Entry System (SMILES) string~\cite{smiles} is a linear sequential representation of a molecule, and there are many examples of models that use autoencoding or masking to create embeddings from this input representation~\cite{wang_smiles-bert_2019,alperstein_all_2019}. Despite their simplicity, SMILES representations have several limitations. Most SMILES that can be written do not correspond to a valid chemical structure, and multiple SMILES can correspond to the same molecule~\cite{krenn_selfies_2022}. To address some of these limitations, Self-Referencing Embedded Strings (SELFIES) were introduced in 2019, and transformer-based models exist that generate embeddings from this input~\cite{krenn_self-referencing_2020,priyadarsini_self-bart_2024}.

Models using graphs or 3D atomic positions as input representations have been more successful. The first examples were convolutional and graph neural networks in 2015 and 2017, respectively~\cite{duvenaud_convolutional_2015,gilmer_neural_2017}. More recent models, GraphMVP and Uni-Mol2, use pre-training strategies with 3D coordinates of the atomic nuclei to attempt to form richer molecular representations~\cite{liu_pre-training_2022,ji_uni-mol2_2024}. These models have been widely used in a variety of drug discovery pipelines, for example, the Ligand-Transformer, which utilises GraphMVP~\cite{zhang_sequence-based_2025}.

In the approaches described above, information about electronic
structure is encoded implicitly in molecular representations based
on chemical connectivity or atomic coordinates. An alternative
approach is to make this information explicit by representing
molecules in terms of their electron density (ED). Supervised
learning approaches have been developed to predict molecular
properties directly from electron densities~\cite{casey_prediction_2020,soares_foundation_2025}.
Electron density-based representations have also been investigated
in the context of protein-ligand binding using the PDBbind
dataset~\cite{suriana_beyond_2025}.

A question of particular interest in molecular representation learning
is whether representations that are equivalent in terms of their
information content are also equivalent in terms of their ability to
facilitate learning. Within the Born-Oppenheimer approximation, the
ground-state electron density of a molecule is determined by the
nuclear charges, nuclear coordinates and number of electrons, assuming
a non-degenerate electronic ground state. Conversely, according to
the Hohenberg-Kohn theorem \cite{Hohenberg1964}, the ground-state electron density determines the external potential up to an additive constant, and thus, for molecules with Coulombic electron–nuclear interactions, the nuclear charges and nuclear coordinates.  Nuclear and electron density representations can therefore, under these conditions, be regarded as equivalent in terms of their information content, since the number of electrons can also be obtained by integrating the electron density.

The two representations may, however, introduce different inductive
biases in the learning of molecular properties. In particular, when
using a nuclear representation, a model may need to learn implicitly
aspects of the relationship between nuclear configurations and
electronic structure to predict properties such as binding affinity
and solubility. Providing the electron density explicitly may
facilitate the learning of such properties by making information
about electronic structure directly accessible to the model.
The relevance of this inductive bias may depend on both the physical
nature of the property to be predicted and the amount of training
data available. 

In this work, we investigate the use of electron density as an inductive bias for molecular representation learning by introducing the Autoencoding Neural Network for Embedding Electron density (ANNEE). We assess the predictive performance of the resulting molecular representations for different quantum mechanical properties, their robustness to perturbations and their transferability to different regions of chemical space. To reduce the computational cost associated with the generation of electron densities, we also investigate the extent to which information about electronic structure can be transferred to molecular graphs through distillation. We find that this approach can improve the prediction of selected quantum mechanical properties, while its application to the prediction of properties relevant to drug discovery requires further developments.

\section{Methods}
\subsection{ANNEE}
\subsubsection{Architecture}

\begin{figure}[h]
\includegraphics[width=\textwidth]{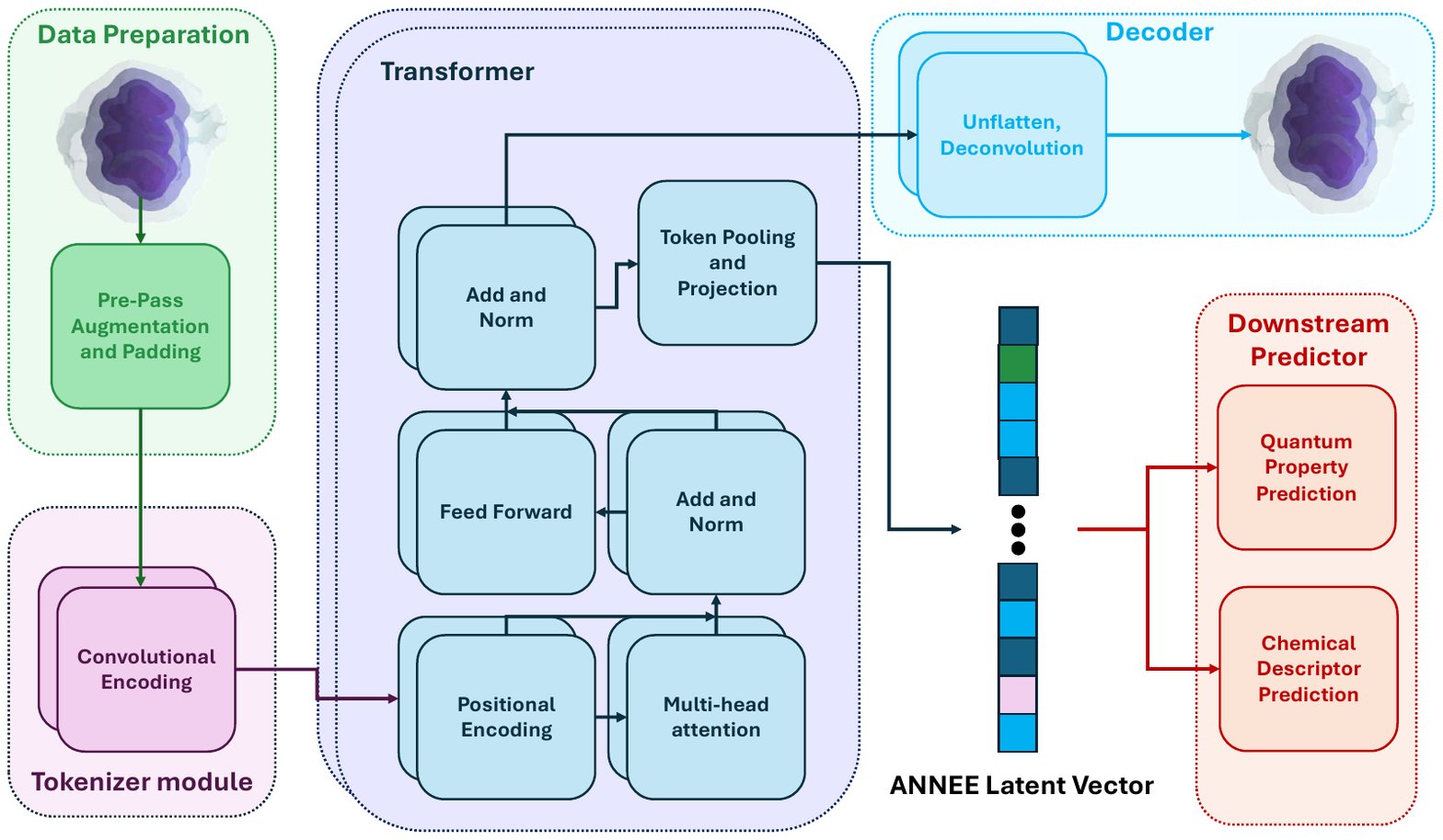}
\caption[ANNEE Architecture]{ANNEE Architecture. Input electron densities are augmented with rotation, translation, noising and padding before being encoded into tokens. Tokens are processed through multiple transformer blocks before being used to reconstruct the clean density. During multi-head attention, a class label is added as an extra token, extracted and projected to form the ANNEE latent vector. This vector can be used for downstream prediction of molecular properties.}
\label{Architecture}
\end{figure}

\begin{center}
\begin{table}
\centering
\begin{tabular}{l r}
 \hline
 Parameter & Value\\
 \hline
Transformer depth & 12 \\
Attention heads &  8 \\
Token dimension & 512 \\
Latent dimension & 512 \\
Kernel size & 24 \\
Kernel overlap & 2 \\
 \hline
\end{tabular}
\caption[ANNEE Architecture values]{Hyperparameters for the architecture of our best-performing model. This creates a model with 47 million parameters.}
\label{Architecture values}
\end{table}
\end{center}

Here we present the Autoencoding Neural Network for Embedding Electron density (ANNEE), an architecture based on the Vision Transformer~\cite{dosovitskiy_image_2021}. The architecture is shown in Figure~\ref{Architecture}. The model is implemented using PyTorch~\cite{paszke_pytorch_2019} and PyTorch Lightning~\cite{lightning}. Our best-performing model has the configuration outlined in Table~\ref{Architecture values} and contains 47 million parameters. Code can be found at \url{https://github.com/EBaker8505/annee}, and the weights of the trained model used here will be made available on Hugging Face.
\subsubsection{Data preparation}
Electron densities used in this study are in units of $e^{-}\,\text{\AA}^{-3}$, with a voxel spacing of $0.1\,\text{\AA}$. Data are batched as three-dimensional tensors, with each dimension zero-padded to the largest sample in the batch. Additional padding of 0--10 voxels is added to either side of the density to show the model examples of EDs at different centres of charge. The ED is then rotated according to quaternions sampled using the Shoemake algorithm to ensure a uniform distribution~\cite{shoemake_iii6_1992}. As mentioned in Section~1, the inferred rotational and translational invariance of a latent space gained from data augmentation is a commonly used alternative to invariant architectures. The ED is permutation invariant by design. Finally, Gaussian noise is added to the density in increasing amounts during training in line with standard image processing architectures~\cite{vincent_extracting_2008}.
\subsubsection{Training}
\begin{equation}\label{eq:annee_loss}
\mathcal{L}
=
\lambda_{\rho}
\frac{1}{N}
\sum_{i=1}^{N}
\left(
\hat{\rho}_i - \rho_i
\right)^2
+
\lambda_{y}
\sum_{j=1}^{M}
\left|
\hat{y}_j - y_j
\right|,
\end{equation}
The loss function is given by Equation~\eqref{eq:annee_loss}, where $\rho_i$ and $\hat{\rho}_i$ are the true and predicted electron densities, respectively. The property predictions, denoted by $\hat{y}_j$, were normalised to be between 0 and 1. In our best-performing model, the two loss terms had equal weight. ANNEE is trained on electron densities obtained from~\cite{jorgensen_equivariant_2022}, with an 80/10/10 training/validation/test split. These densities were calculated using the VASP program~\cite{vasp}. ANNEE is trained to predict 12 properties from QM9, as shown in Table~\ref{Definitions}, as well as 8 chemical descriptors. These are the numbers of electrons, hydrogen-bond donors, hydrogen-bond acceptors, aromatic rings, amide bonds, heavy atoms, rings and rotatable bonds, all calculated with RDKit~\cite{rdkit}. Functionality is included for a contrastive term to attempt to force representations of the same molecule but at different rotations or translations to be the same via the InfoNCE loss~\cite{infonce}. However, this was found to be unnecessary to enforce the invariance and degraded the accuracy in downstream prediction.
\subsubsection{Parameters}
Our best-performing model was trained for 600 epochs on 4 NVIDIA H200 GPUs, constituting 2,400 hours of wall time. The learning rates were set at $5 \times 10^{-5}$ for the compressor-decompressor network, and $1 \times 10^{-5}$ for the downstream MLP. An exponential scheduler with $\gamma = 0.99$ was applied to both learning rates. After 400 epochs, the dataset was modified so as to upsample molecules with low molecular mass, as molecular weight correlated with high losses in the validation set, potentially caused by the lack of training examples.
\subsection{QM9}
QM9 is a dataset of energy-minimised small molecules with at most nine heavy atoms~\cite{ruddigkeit_enumeration_2012,ramakrishnan_quantum_2014}. Along with the structures, the dataset contains information about various molecular properties of the small molecules, as defined in Table~\ref{Definitions}.

In 2022, Jørgensen et al. performed DFT calculations using VASP and the Atomic Simulation Environment~\cite{ase} on these molecules and provided their electron densities, which we have used extensively in this study~\cite{jorgensen_equivariant_2022}.

In addition, it should be noted that the electron densities obtained from these calculations are pseudo-electron densities. These calculations yield pseudo-electron densities, which differ from the all-electron densities primarily in the vicinity of the nuclei. The formal equivalence between nuclear and electron density representations discussed in the Introduction does not therefore necessarily extend to the representations used in this work. The use of pseudo-electron densities enables us to represent primarily the valence electronic structure, which is of particular relevance to chemical bonding and intermolecular interactions. This approximation also reduces the range of electron density values to be represented, thus facilitating the training of the model.

\begin{center}
\begin{table}
\centering
\begin{tabular}{c c c}
 \hline
 Symbol & Name & Unit\\
 \hline
 $\mu$ & Dipole moment & Debye (D)\\
 $\alpha$ & Polarisability & $a_0^3$ \\
$\epsilon_{\mathrm{HOMO}}$ & Highest occupied molecular orbital energy & Hartree (Ha) \\
$\epsilon_{\mathrm{LUMO}}$ & Lowest unoccupied molecular orbital energy & Hartree (Ha) \\
$\Delta\epsilon$ & Gap between HOMO and LUMO & Hartree (Ha) \\
$\langle R^2\rangle$ & Electronic spatial extent & $a_0^2$ \\
 ZPVE & Zero-point vibrational energy & Hartree (Ha) \\
 $U_0$ & Internal energy at 0~K & Hartree (Ha) \\
 $U_{298}$ & Internal energy at 298.15~K & Hartree (Ha) \\
 $H_{298}$ & Enthalpy at 298.15~K & Hartree (Ha) \\
 $G_{298}$ & Free energy at 298.15~K & Hartree (Ha) \\
 $C_{\mathrm{v}}$ & Heat capacity at 298.15~K & $\mathrm{cal\,mol^{-1}\,K^{-1}}$ \\
 \hline
\end{tabular}
\caption[QM9 property definition]{Definition of quantities from QM9 used in the training and validation of ANNEE.}
\label{Definitions}
\end{table}
\end{center}

\subsection{Therapeutics Data Commons (TDC)}
As an evaluation of the biological relevance of ANNEE embeddings, we study their predictive power on TDC~\cite{huang_therapeutics_2021}, in particular the ADMET benchmarks. To do this, we must extrapolate beyond QM9, which we achieve by both physics-based and data-driven methods. For all evaluations, the data were partitioned using the standard scaffold split, and test set performance was reported. For some methods, we train a simple multilayer perceptron and an Extra Trees regressor, implemented with scikit-learn~\cite{pedregosa_scikit-learn_2011}. For ANNEE prediction of solubility, we utilise the Kumo Tabular ``small'' model~\cite{nvidia_kumo_card,kumo}.
\subsection{DFT}

Our electronic structure calculation involved conformer generation with RDKit, geometry optimisation with the MMFF force field~\cite{halgren_merck_1996} and finally a single-point DFT calculation. We use GPAW for this calculation, using the PBE functional~\cite{pbe} and a plane-wave basis set, in line with the training data we used from QM9~\cite{mortensen_gpaw_2024}. The convergence values were set to $10^{-6}$, $10^{-6}$ and $10^{-8}$ for the energy, density and eigenstates, respectively. As in the case of the VASP densities that we have utilised in ANNEE's training, we calculate the pseudo-density, as nuclear cusps are calculated less accurately and contain little information relevant to the interactions of interest. The densities were evaluated with a grid refinement factor of 2, which approximates the $0.1\,\text{\AA}$ spacing found in the training data.

DFT was run on the AqSolDB database~\cite{sorkun_aqsoldb_2019}, chosen as it is of immediate relevance to drug discovery pipelines. DFT calculations failed to converge for 137 molecules, and these were removed from evaluations on this dataset for all models and embeddings, leaving training, validation and test sets of 6750, 972 and 1,936 molecules respectively.
\subsection{GRANNEE}

GRANNEE is implemented in PyTorch~\cite{paszke_pytorch_2019} and PyTorch Geometric~\cite{fey_fast_2019}, with molecular graphs constructed using RDKit.

Each atom is described by seven properties: its element, the number of connections it makes, the number of hydrogens attached to it, hybridisation, formal charge, whether it is aromatic and whether it lies in a ring. Bonds are similarly described by three properties: the bond type, conjugation and ring membership. Hydrogen atoms are not encoded.

Message passing is performed by GINE convolution~\cite{hu_strategies_2020}. We selected this operator over connectivity-only convolutions as it allows chemically meaningful edge features, including bond type, conjugation, and ring membership, to influence every message. This choice is also adopted in MiniMol~\cite{klaser_minimol_2024}, where it was found to outperform alternative operators in direct comparisons. The GINE convolution updates each atom's representation as
\begin{equation}
\mathbf{h}_i' = \mathrm{MLP}\!\left( (1 + \epsilon)\,\mathbf{h}_i + \sum_{j \in \mathcal{N}(i)} \mathrm{ReLU}\!\left( \mathbf{h}_j + \mathbf{e}_{ij} \right) \right),
\end{equation}

\noindent where $\mathcal{N}(i)$ is the set of atoms bonded to atom $i$, $\epsilon$ is a learned scalar, and the MLP is a two-layer network with a ReLU nonlinearity between its layers. Three GINE layers are applied, each followed by layer normalisation, a ReLU nonlinearity and a residual connection. Node representations are pooled to a single vector per molecule by attentional aggregation.

\subsubsection{Data preparation}
GRANNEE is trained on the same split of QM9 molecules as ANNEE. In contrast to ANNEE, no augmentation is applied, since a bond graph is already invariant to rotation, translation and atom ordering by construction rather than by training.

We note that GRANNEE is trained exclusively on QM9, whose molecules are substantially smaller and less chemically diverse than those in the ADMET benchmarks of Section~3.3. Nevertheless, unknown-feature encoding and size-independent message passing with global pooling allow the architecture to be applied beyond the QM9 chemical space.

For comparison, GRANNEE was also trained on the same QM9 split using Uni-Mol2 embeddings derived from the 1.1-billion-parameter model.

\subsubsection{Training}
The loss in Equation~\eqref{eq:grannee_loss} combines mean-squared error (MSE) with a contrastive term.
\begin{equation}\label{eq:grannee_loss}
\mathcal{L} = \frac{1}{B}\sum_{i=1}^{B} \left\| \hat{\mathbf{z}}_i - \mathbf{z}_i \right\|^2 + \lambda \, \mathcal{L}_{\mathrm{InfoNCE}},
\end{equation}

\begin{equation}
\mathcal{L}_{\mathrm{InfoNCE}} = -\frac{1}{B}\sum_{i=1}^{B} \log \frac{\exp\!\left( \cos(\hat{\mathbf{z}}_i, \mathbf{z}_i) / \tau \right)}{\sum_{j=1}^{B} \exp\!\left( \cos(\hat{\mathbf{z}}_i, \mathbf{z}_j) / \tau \right)},
\end{equation}

\noindent where $\hat{\mathbf{z}}_i$ and $\mathbf{z}_i$ are the predicted and true latent vectors of molecule $i$ within a batch of $B$ molecules. The InfoNCE term is applied with weight $\lambda = 0.5$ and temperature $\tau = 0.1$.

\subsubsection{Joint training with property prediction}
GRANNEE was also trained to predict the same QM9 and chemical descriptor properties as ANNEE. We added the root mean squared error (RMSE) of the property predictions to the loss, as shown in Equation~\eqref{eq:grannee_joint_loss}.
\begin{equation}
\mathcal{L}_{\mathrm{joint}}
=
\mathcal{L}_{\mathrm{distill}}
+
\lambda_{\mathrm{prop}}
\sqrt{
    \frac{1}{BP}
    \sum_{i=1}^{B}
    \sum_{p=1}^{P}
    \left(\hat{y}_{ip} - y_{ip}\right)^2
},
\label{eq:grannee_joint_loss}
\end{equation}
where $\hat{y}_{ip}$ and $y_{ip}$ are the normalised direct graph prediction and
reference value for property $p$ of molecule $i$, $P$ is the number of
property heads, and $\lambda_{\mathrm{prop}}$ is the weight assigned to
the property loss. Both loss terms update the shared graph encoder.

\subsubsection{Parameters}
\begin{figure}[h]
    \includegraphics[width=\textwidth]{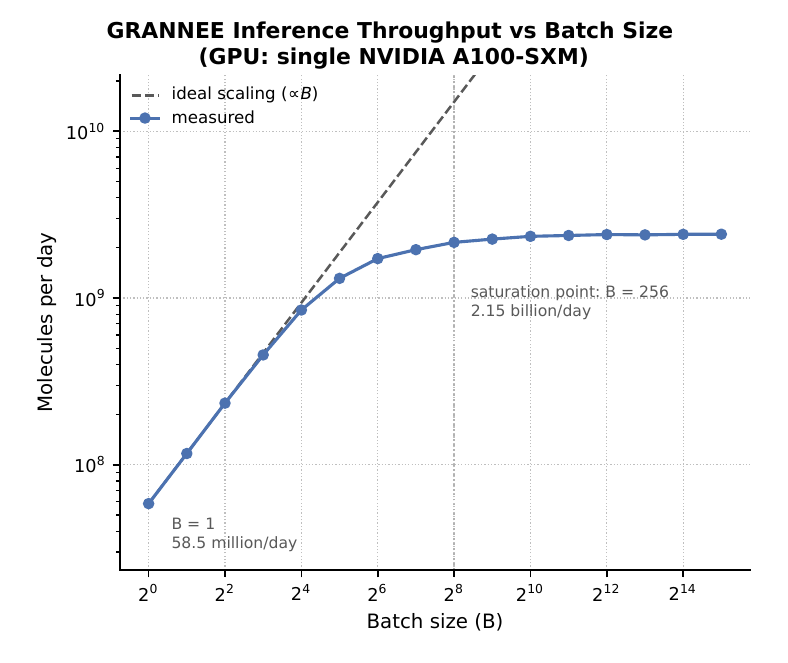}
    \caption[Inference time]{GRANNEE substantially reduces the computational cost of generating molecular embeddings. Inference throughput saturates at 2.15 billion molecules per day on a single GPU with a batch size of 256. Furthermore, median inference time varies by only 1.6\% across molecules containing 11--200 atoms, indicating that inference time is largely independent of molecular size. }
    \label{Inference time}
\end{figure}

GRANNEE was trained for 100 epochs on a single NVIDIA A100-SXM. The AdamW optimiser~\cite{adamw} was used with a learning rate of $3 \times 10^{-3}$, weight decay of $0.01$ and a batch size of $256$. No learning rate schedule was applied and training was performed in full precision. The inference throughput reported in Figure~\ref{Inference time} was measured on a single NVIDIA A100-SXM. The GRANNEE model contains 8,446,468 parameters, fewer than ANNEE itself by a factor of 5.6.

\section{Results}

\subsection{Reconstruction}

\begin{figure}[h]
    \includegraphics[width=\textwidth]{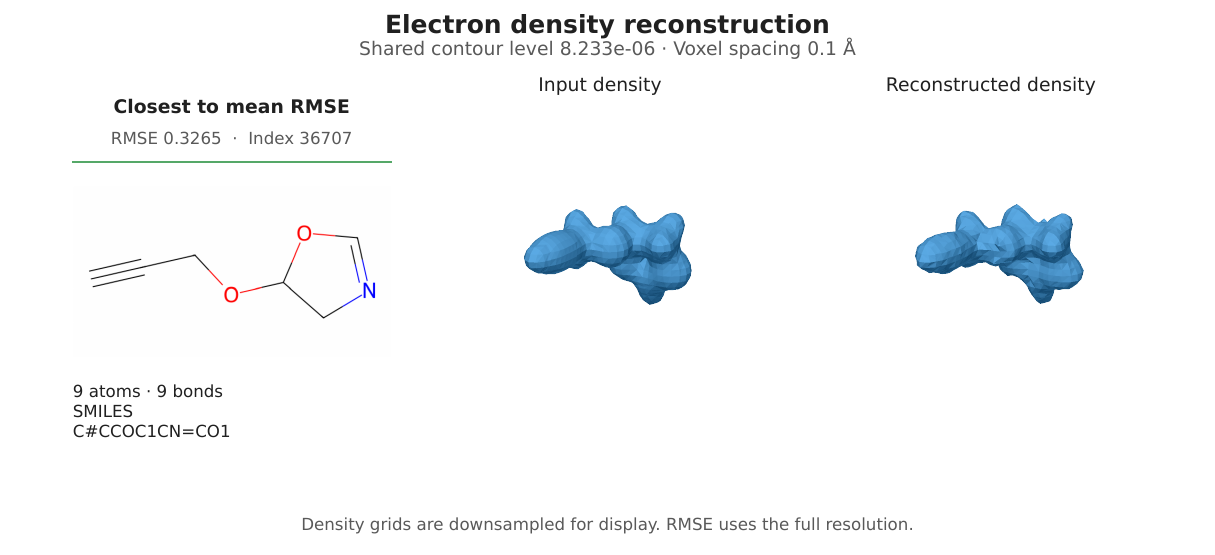}
    \caption[Electron Density Reconstruction]{Reconstruction of electron density on a typical test set molecule shown as a contour. The reconstructed density reproduces the main structural features of the molecule. Density around highly electronegative atoms is predicted less well, due to the sharper gradients in the DFT ground truth.}
    \label{Reconstruction Figure}
\end{figure}

Figure~\ref{Reconstruction Figure} shows the reconstruction of the electron densities of a typical molecule in the QM9 test set. We see that the overall molecular shape is well captured.

\subsection{ANNEE Embeddings}

\subsubsection{Quantum Property Prediction}
\begin{figure}[h]
    \includegraphics[width=\textwidth]{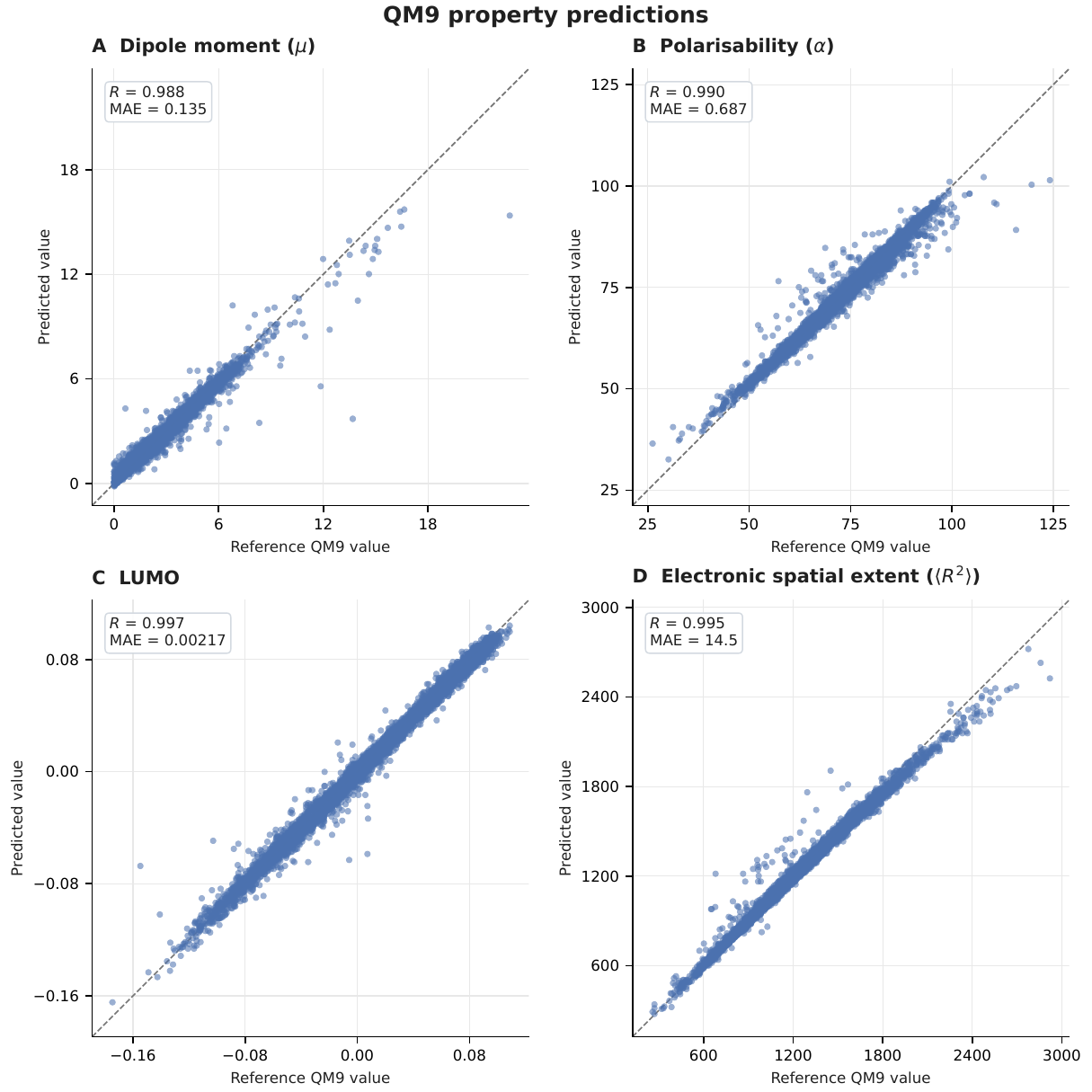}
    \caption[QM9 Property Prediction]{QM9 Property Prediction from the trained MLP in the ANNEE architecture. Performance is shown on test set data, with all properties in the units defined in Table~\ref{Definitions}. ANNEE enables accurate predictions of the quantum mechanical properties considered here.}
    \label{QM9 Prediction Figure}
\end{figure}

Figure~\ref{QM9 Prediction Figure} displays ANNEE's performance on the QM9 benchmark. Table~\ref{tab:qm9_benchmark} compares this performance with other representation methods. ANNEE shows the strongest performance on selected electronic properties, particularly energetic ones like HOMO and LUMO energies. In addition, ANNEE shows stronger performance than the other electron density input model, 3DGrid-VQGAN, on almost every property.

\begin{table*}[t]
\centering
\caption[QM9 benchmark]{Mean absolute errors (MAEs) on QM9, in the units given in Table~\ref{Definitions}. Comparison values are from Table~5 of Soares et al.~\cite{soares_foundation_2025}, with the DTNN value for $\langle R^2\rangle$ from Table~15 of Ref.~\cite{ted}. Bold indicates the lowest displayed MAE in each column, including ties.}
\label{tab:qm9_benchmark}
\resizebox{\textwidth}{!}{%
\begin{tabular}{l*{12}{r}}
\hline
Model
& $\alpha$
& $C_{\mathrm{v}}$
& $G_{298}$
& $\Delta\epsilon$
& $H_{298}$
& $\epsilon_{\mathrm{HOMO}}$
& $\epsilon_{\mathrm{LUMO}}$
& $\mu$
& $\langle R^2\rangle$
& $U_0$
& $U_{298}$
& ZPVE \\
\hline
A-FP
& 0.49 & 0.25 & 0.89 & 0.00520 & 0.89 & 0.0036 & 0.0041 & 0.4510 & 26.84 & 0.8980 & 0.8900 & 0.00207 \\
123-gnn
& \textbf{0.27} & \textbf{0.09} & \textbf{0.05} & 0.00480 & \textbf{0.04} & 0.0034 & 0.0035 & 0.4760 & 22.90 & \textbf{0.0427} & 0.1110 & \textbf{0.00020} \\
GC
& 1.37 & 0.65 & 3.41 & 0.01126 & 3.41 & 0.0072 & 0.0092 & 0.5830 & 35.97 & 3.4100 & 3.4100 & 0.00299 \\
CM
& 0.85 & 0.39 & 2.27 & 0.00860 & 2.27 & 0.0051 & 0.0064 & 0.5190 & 46.00 & 2.2700 & 2.2700 & 0.00207 \\
DTNN
& 0.95 & 0.27 & 2.43 & 0.01120 & 2.43 & 0.0038 & 0.0051 & 0.2440 & 17.00 & 2.4300 & 2.4300 & 0.00170 \\
MPNN
& 0.89 & 0.42 & 2.02 & 0.00660 & 2.02 & 0.0054 & 0.0062 & 0.3580 & 28.50 & 2.0500 & 2.0000 & 0.00216 \\
MoLFormer-XL
& 0.33 & 0.14 & 0.34 & 0.00380 & 0.25 & 0.0029 & 0.0027 & 0.3610 & 17.06 & 0.3211 & 0.2500 & 0.00030 \\
SMI-TED-289M
& \textbf{0.27} & 0.12 & 0.11 & 0.00360 & 0.09 & 0.0027 & 0.0026 & 0.3840 & 14.72 & 0.0850 & \textbf{0.0905} & \textbf{0.00020} \\
SELFIES-TED
& 0.66 & 0.43 & 2.29 & 0.00840 & 2.70 & 0.0054 & 0.0071 & 0.6223 & 38.83 & 2.9195 & 2.6551 & 0.00320 \\
\hline
3DGrid-VQGAN
& 0.93 & 0.34 & 0.89 & 0.00880 & 1.31 & 0.0058 & 0.0057 & 0.2060 & \textbf{8.35} & 1.1400 & 1.3900 & 0.00030 \\
ANNEE
& 0.69 & 0.18 & 1.09 & \textbf{0.00290} & 1.18 & \textbf{0.0022} & \textbf{0.0022} & \textbf{0.1350} & 14.48 & 1.1150 & 1.1200 & 0.00078 \\
\hline
\end{tabular}%
}
\end{table*}

\subsubsection{Rotational Invariance}
\begin{figure}[h]
    \includegraphics[width=\textwidth]{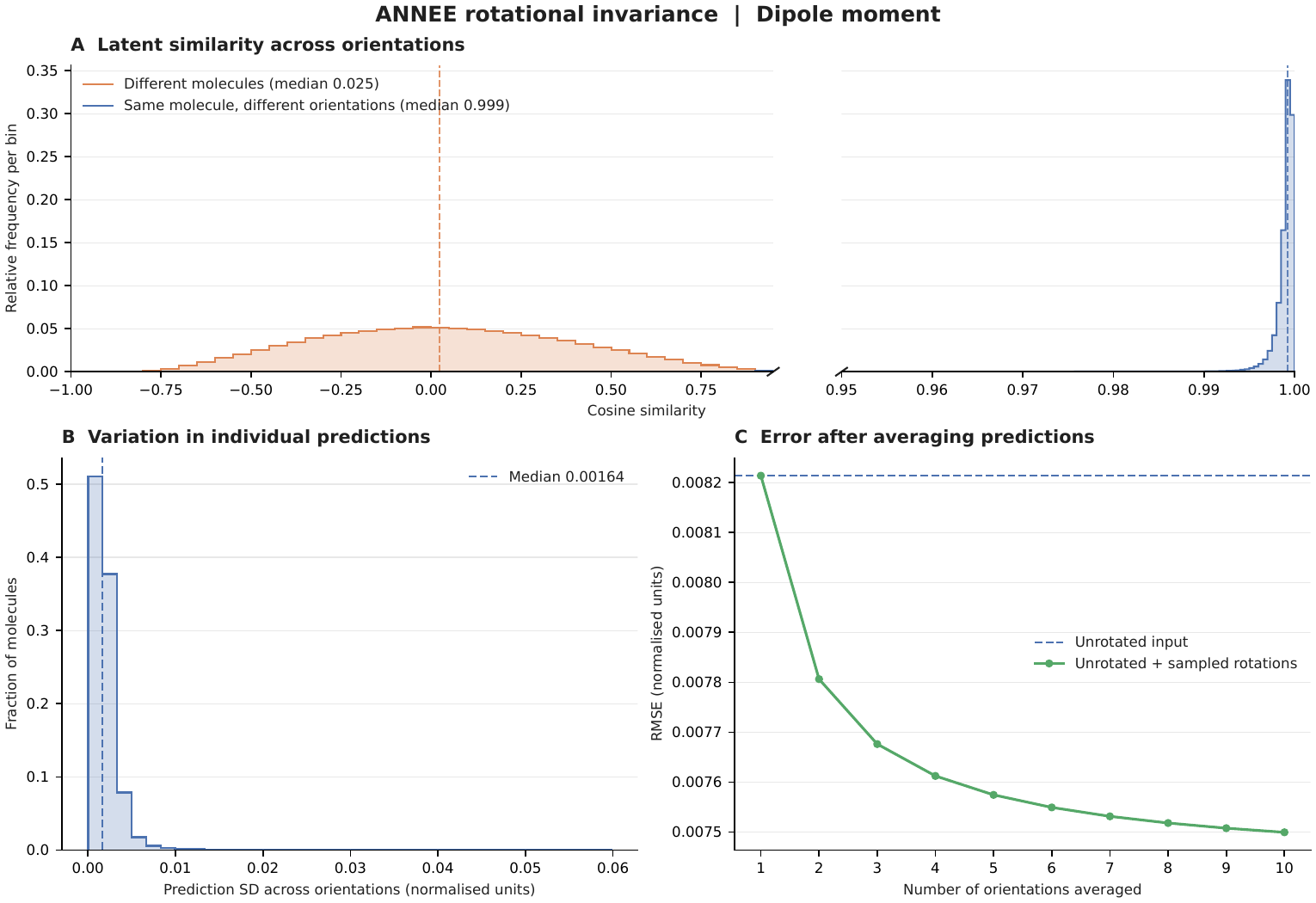}
    \caption[Illustration of rotational invariance in ANNEE latent space]{Illustration of rotational invariance in ANNEE latent space. A: Comparison of the cosine similarity of different rotations of the same molecule and the similarity of different molecules. Embeddings of different rotations of the same molecule are more similar than embeddings of different molecules. B: Variance in dipole moment prediction with respect to the rotated input. The predicted dipole moments exhibit a weak dependence on molecular orientation. C: Improvement of prediction upon averaging different rotations. Averaging predictions over different molecular orientations results in a modest improvement in accuracy.}
    \label{Rotational Invariance}
\end{figure}

ANNEE embeddings were calculated for the QM9 dataset using the data obtained from~\cite{jorgensen_equivariant_2022}, for multiple different rotational orientations of the input density. These orientations are once again sampled with the Shoemake algorithm~\cite{shoemake_iii6_1992}. The densities were compressed without added noise and with the tensor placed at its centre of charge. The ANNEE embeddings exhibit approximate rotational invariance, as indicated by the substantially greater similarity between embeddings of different orientations of the same molecule than between embeddings of different molecules (Figure~\ref{Rotational Invariance}A). This also translates to the downstream predictions, as shown in panel B. However, their invariance is weaker than that of the embeddings. In panel C, we see that some gain can be made in downstream predictive accuracy by averaging results from molecules at different orientations. However, the gain is minimal and saturates after around 10 orientations.

\subsubsection{Stability to noise}
\begin{figure}[h]
    \includegraphics[width=\textwidth]{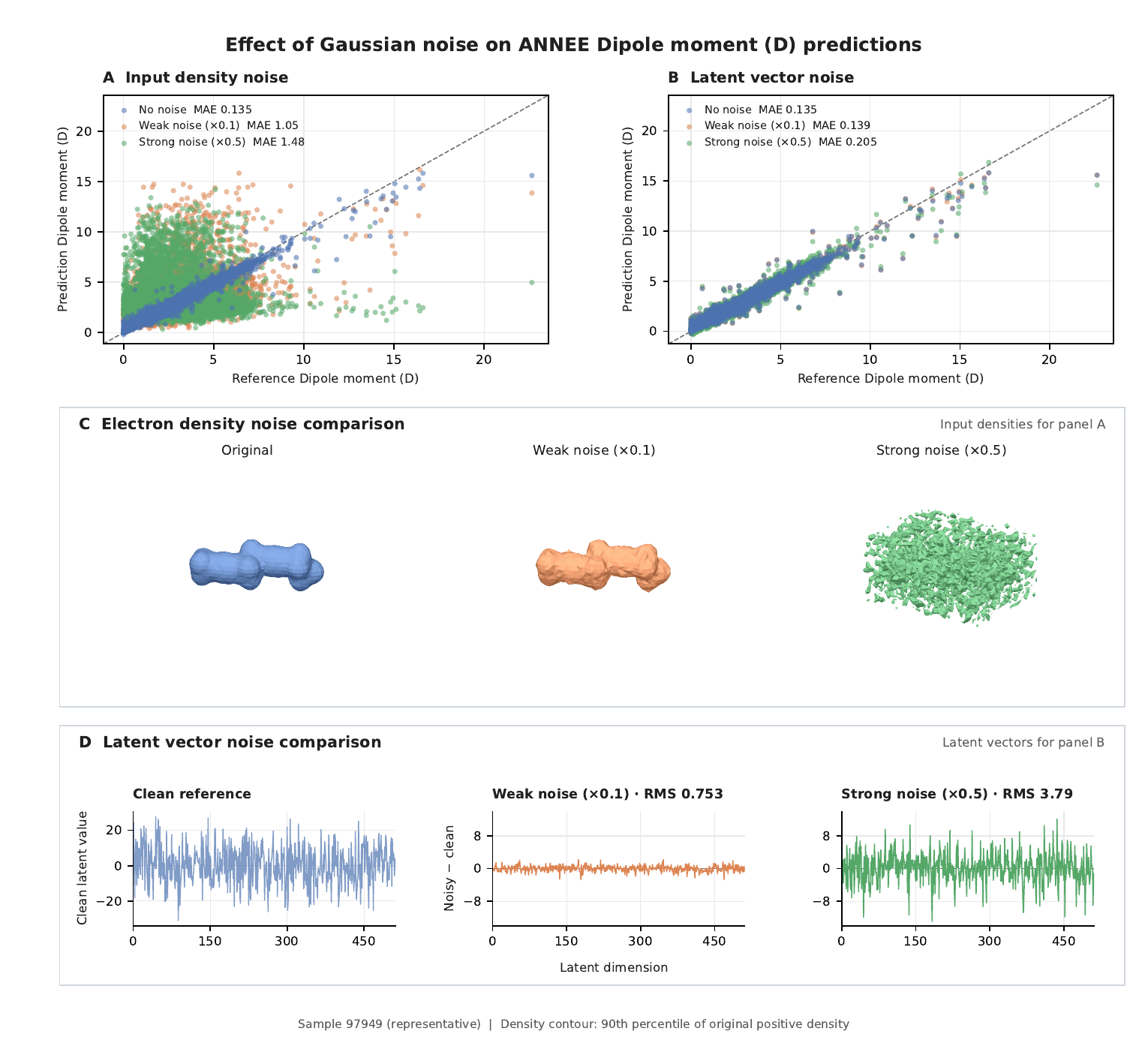}
    \caption[Comparison of noising latent and real spaces]{Evaluation of ANNEE performance upon noising both the real and latent spaces relative to the standard deviation within a batch of 16 samples. A: Dipole moment predictions made at varying levels of noise added to the input electron density. Perturbations of the input electron density result in a substantial decrease in predictive accuracy, indicating that, despite the model being trained to be stable to noise, the predictions remain sensitive to perturbations of the input electron density. B: Dipole moment predictions made at varying levels of noise added to the latent vector. We see a much more stable dipole moment prediction, indicating the latent space is more stable to this type of perturbation. C/D: Illustrations of the noise levels in an example ED/embedding.}
    \label{Noise Comparison}
\end{figure}

A dataset of ANNEE embeddings of the QM9 molecules was corrupted with Gaussian noise weighted by the per-dimension standard deviation between vectors in a batch of 16 samples. Similarly, input densities were noised based on their standard deviation and used to generate embeddings. Figure~\ref{Noise Comparison} shows that adding Gaussian noise to the real-space electron density rapidly degrades the performance of downstream prediction, even in low-noise regimes. However, as is evident from panel B, adding a similar amount of noise to latent vectors relative to the variance across a batch has a much smaller effect on the performance. Dipole predictions were more sensitive to perturbations of the input density than to perturbations of the latent vector at the noise levels tested. This difference was already apparent at the weaker noise level.

\subsubsection{AqSolDB}
Electron densities were calculated using DFT as outlined in Section~2 for molecules in AqSolDB. ANNEE embeddings were then derived from these densities via compression at a batch size of 1, without added noise and with the tensor placed at its centre of charge. Some calculations failed to converge, and the corresponding molecules were therefore removed from all datasets, leaving training, validation and test sets of 6,750, 972 and 1,936 molecules, respectively.

\begin{figure}
    \includegraphics[width=\textwidth]{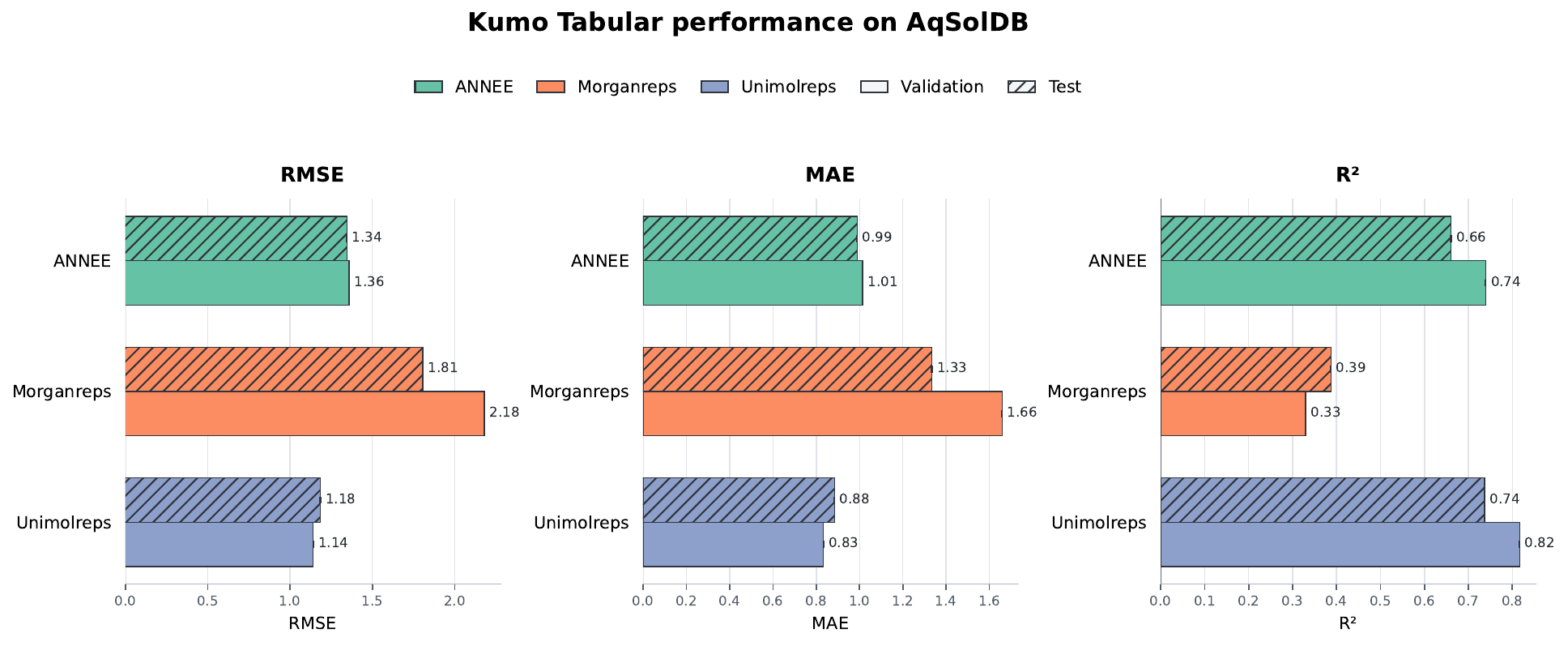}
    \caption[ANNEE Performance on AqSolDB]{Performance of different embeddings on a slightly reduced subset of AqSolDB using Kumo Tabular~\cite{nvidia_kumo_card}. ANNEE embeddings enable more accurate predictions of aqueous solubility than Morgan fingerprints, although the model was trained only on molecules with at most nine heavy atoms drawn from C, N, O and F.}
    \label{AqSolDB Performance}
\end{figure}

Figure~\ref{AqSolDB Performance} compares the predictive performance of ANNEE and Uni-Mol2 embeddings on the AqSolDB benchmark using Kumo Tabular ``small'', as well as Morgan fingerprints~\cite{ecfp} using the same method. ANNEE and Uni-Mol2 show far stronger performance than Morgan fingerprints. This demonstrates strong extrapolation of the ANNEE fingerprint across DFT method, dataset composition and downstream task. ANNEE's performance is close to but slightly lower than that of Uni-Mol2. It is unsurprising that the performance is weaker, as Uni-Mol2 has been trained on a much larger amount of data, as well as a far larger range of chemical compositions and sizes.

\subsection{GRANNEE}

\subsubsection{QM9}
\begin{figure}
    \includegraphics[width=\textwidth]{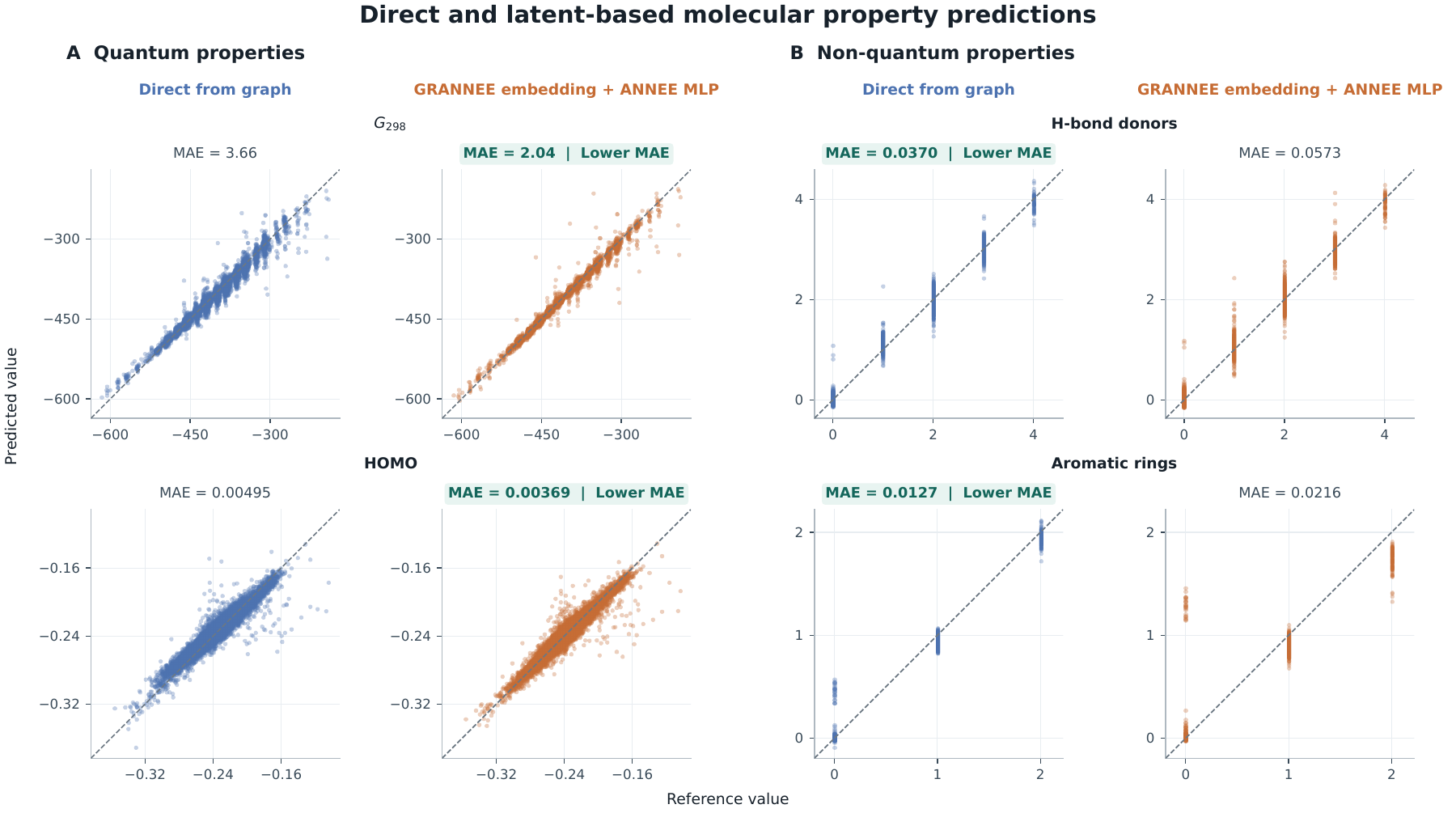}
    \caption[GRANNEE Performance on QM9]{Predictions of quantum properties (A) and chemical descriptors (B) by two methods. Blue denotes direct predictions made during GRANNEE training. Orange denotes predictions made from GRANNEE embeddings after training. We see that for quantum properties, prediction from the embedding outperforms direct prediction, whereas for chemical descriptors the reverse is true. This shows that in this training regime ANNEE embeddings provide the graph with a route to more accurate quantum predictions not available to it before, but not for simple chemical descriptors.}
    \label{GRANNEE Quantum}
\end{figure}

A graph model (GRANNEE) was trained to predict ANNEE embeddings, as well as downstream properties directly. Figure~\ref{GRANNEE Quantum} illustrates that stronger predictions of quantum properties (panel A) can be made via the predicted ANNEE embedding, rather than direct prediction from the graph. For chemical descriptors (panel B), the reverse is true. Here, direct graph prediction is the stronger method. On held-out QM9 molecules, applying the ANNEE property head to GRANNEE-predicted embeddings gave lower errors for HOMO energy and \(G_{298}\) than direct graph prediction. Direct prediction gave lower errors for hydrogen-bond donor count and aromatic ring count.
\subsubsection{TDC}
We compared three versions of GRANNEE on the ADMET regression benchmark. GRANNEE (ANNEE-distilled) is the model discussed above. GRANNEE (Uni-Mol2-distilled) uses the same architecture but was trained to predict Uni-Mol2 vectors instead of ANNEE vectors. GRANNEE (random) uses the same architecture without distillation and essentially represents the raw graph input.

\begin{figure}
    \includegraphics[width=\textwidth]{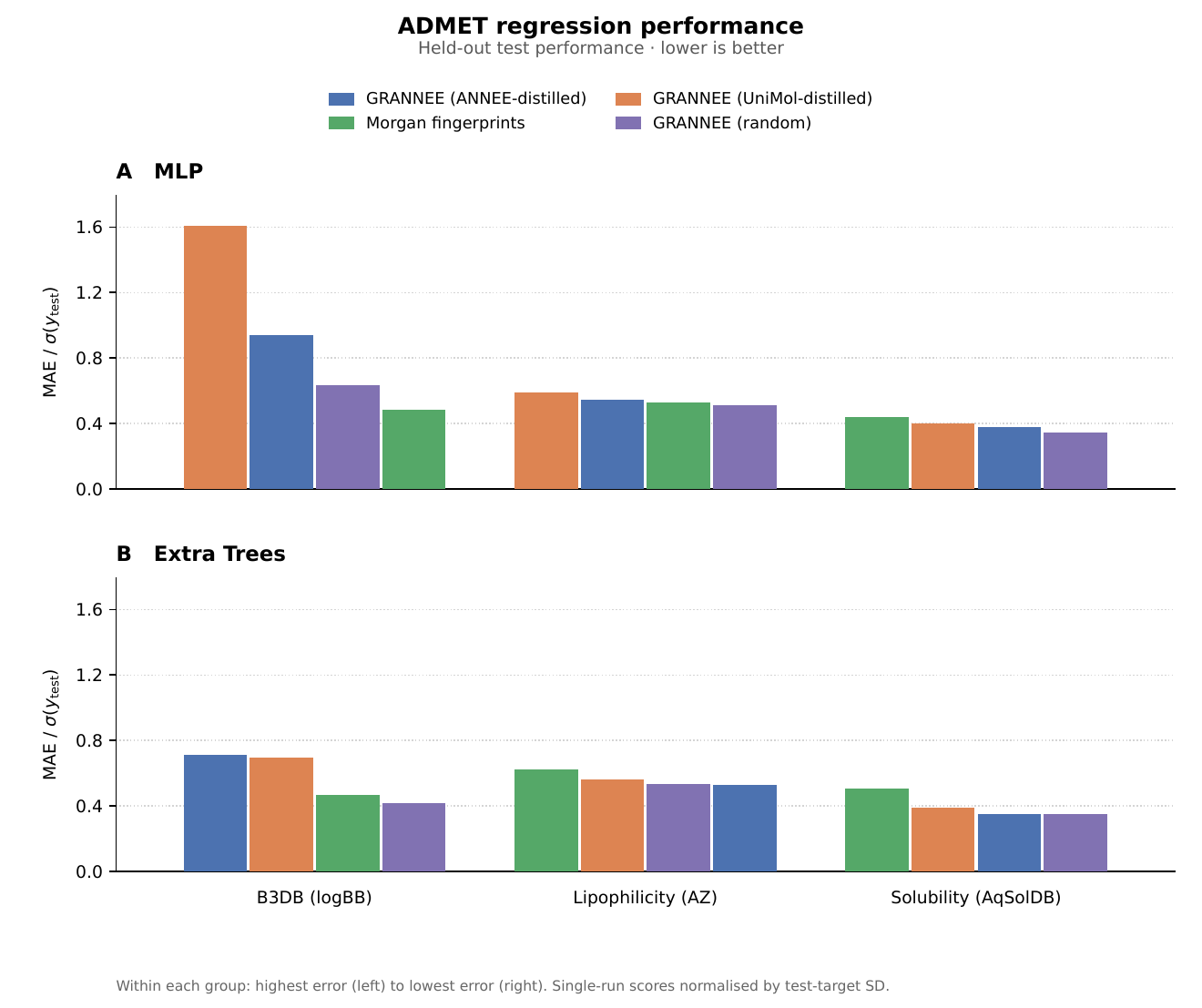}
    \caption[GRANNEE Performance on ADMET]{Predictive performance of GRANNEE embeddings on ADMET regression tasks with simple machine learning methods. We compare GRANNEE models trained to distil Uni-Mol2 and ANNEE and see that in 5 out of 6 runs the ANNEE distillation is superior. However, simple embeddings of Morgan fingerprints and a non-distilled graph network still mostly outperform either form of GRANNEE, indicating the limited benefits of distilling ANNEE embeddings into molecular graphs for ADMET property prediction.}
    \label{GRANNEE ADMET}
\end{figure}

Figure~\ref{GRANNEE ADMET} shows that graph networks distilled on ANNEE vectors outperform those distilled on Uni-Mol2 vectors in 5 out of 6 held-out test set regression tasks. However, Morgan fingerprints and GRANNEE (random) often show stronger performance than either, demonstrating that GRANNEE embeddings do not yet show utility in the biological property prediction regime.

\section{Discussion}
In this work, we have investigated the use of electron density as an inductive bias for molecular representation learning. We have found that representations learned from electron densities are particularly effective in the prediction of selected electronic properties, including dipole moments and frontier orbital energies. These representations exhibit approximate rotational invariance, and the prediction of dipole moments is relatively robust to Gaussian perturbations of the learned embeddings. Of particular interest for drug discovery is the observation that molecular representations learned from electron densities in a relatively restricted chemical space can be transferred to the prediction of aqueous solubility in a substantially larger and more diverse chemical space.

We have considered two different approaches to introducing electronic structure as an inductive bias for molecular representation learning. In ANNEE, this inductive bias is introduced through the choice of the input representation, whereas in GRANNEE it is introduced through the choice of the training objective. The latter approach removes the need to perform explicit electronic structure calculations at inference. Our results suggest that the benefits of these inductive biases depend on the nature of the molecular properties to be predicted. Further work will be required to establish under which conditions the explicit representation of electronic structure facilitates molecular learning, and how the benefits of such a representation can be retained upon distillation into molecular graphs.

A question of particular interest in this context is whether
the redistribution of electrons upon molecular formation
could facilitate the learning of molecular properties, or whether
a representation based on the superposition of isolated
atomic electron densities (the promolecular electron density)
is sufficient. The difference between the molecular and
promolecular electron densities reflects the redistribution
of electrons arising from interactions between atoms within
a molecule. A comparison of these two representations may
therefore enable us to establish the extent to which the
inductive bias introduced by electron density representations
arises from the electronic structure of the constituent atoms
or from the changes in electronic structure upon molecular
formation. This distinction is also of practical relevance,
since promolecular electron densities can be generated
without performing electronic structure calculations for
individual molecules. The use of promolecular electron densities may thus provide
an alternative to distillation for reducing the computational
cost of electron density-based molecular representation
learning.

\section{Limitations}

An important question that remains to be addressed is to what
extent the predictive performance of ANNEE can be attributed
specifically to the inductive bias introduced by the electron
density representation. To address this question, it will be
of interest to compare nuclear, promolecular and molecular
electron density representations using the same architecture
and training procedure, and to establish how their relative
performance depends on the physical nature of the property
to be predicted and the amount of training data available.
It will also be of interest to investigate whether combining
nuclear and electronic representations can facilitate molecular
learning by exploiting the different inductive biases introduced
by these representations.

ANNEE was trained on a relatively small dataset compared with
those used to train current molecular foundation models.
It will thus be of interest to investigate the extent to which
the predictive performance of both ANNEE and GRANNEE can be
improved by training on larger and more diverse datasets
such as OMol25~\cite{levine_open_2026}.

We also note that in the present implementation of ANNEE, molecules are represented by the electron densities corresponding to individual conformations.
Since many molecular properties depend on the statistical
properties of conformational ensembles, an interesting extension
of the approach presented here will be to generate molecular
representations from the electron densities of such ensembles.
\section{Acknowledgements}
The authors would like to thank Pietro Sormanni, Kevin Cheng, Nika Vinkovic, Jan Heise, Adelie Louet and Chiara Arena for their helpful conversations. ChatGPT was used in implementing the code for this work and for checking the manuscript for spelling and punctuation errors. Machine learning and analysis were carried out on the CSD3 and Isambard supercomputers in the United Kingdom.

\section{Code Availability}
Code will be made available at https://github.com/EBaker8505/annee. Weights for our best performing ANNEE and GRANNEE models will be provided through Hugging Face, with instructions on github.

\clearpage

\bibliographystyle{unsrt}
\bibliography{references}

\clearpage

\section{Supplementary Information}

\begin{figure}[h]
    \includegraphics[width=\textwidth]{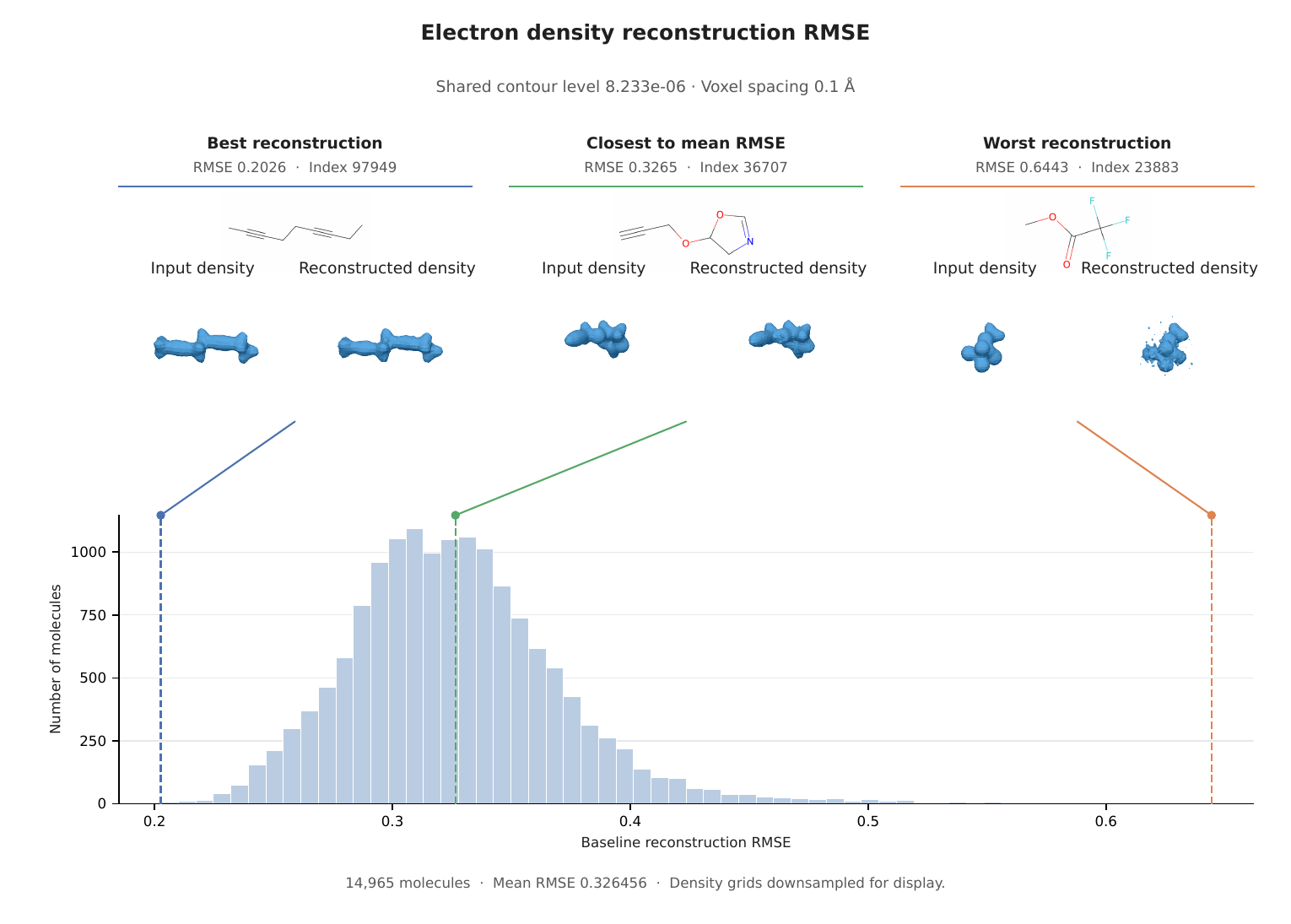}
    \caption[Reconstruction Histogram]{Histogram of reconstruction RMSE with representative molecules shown. The distribution of reconstruction errors is centred close to the error of the representative molecule shown in Figure~\ref{Reconstruction Figure}. Some molecules have particularly high or low RMSE and, as is displayed by the example molecules, this often correlates with a high or low electronegative atom count, respectively.}
    \label{Reconstruction Histogram}
\end{figure}

\end{document}